\documentclass[conference]{IEEEtran}
\usepackage[hmargin=1.03in,vmargin=1.04in,includefoot,footskip=19pt,columnsep=10pt]{geometry}
\usepackage{xurl}
\usepackage{cite}
\usepackage{amsmath,amssymb,amsfonts}
\usepackage{array}
\usepackage{graphicx}
\usepackage{microtype}
\usepackage{flafter}
\usepackage{textcomp}
\usepackage{xcolor}
\usepackage{tikz}
\usetikzlibrary{arrows.meta,positioning,shapes.geometric,calc}
\usepackage[hidelinks]{hyperref}
\hypersetup{
    pdftitle={FedSim: Topology-Aware Simulation of Geo-Distributed Federated Learning},
    pdfauthor={Deniz Altunkapan, Maximilian Peresunchak, Viorel Tsigos, Nico Reng, Silas Aidam},
    pdfkeywords={federated learning, geo-distributed systems, discrete-event simulation}
}
\newcolumntype{P}[1]{>{\raggedright\arraybackslash}p{#1}}
\AddToHook{env/table/begin}{\setlength{\extrarowheight}{0.95pt}}
\newcommand{\figref}[1]{\hyperref[#1]{Fig.~\ref*{#1}}}
\newcommand{\tabref}[1]{\hyperref[#1]{Table~\ref*{#1}}}
\newcommand{\simseconds}[1]{\pgfmathprintnumber[fixed,precision=2]{#1}\,s}
\newcommand{\blendpct}[1]{\pgfmathprintnumber[fixed,fixed zerofill,precision=2]{\fpeval{100*(#1)}}\%}
\def\BibTeX{{\rm B\kern-.05em{\sc i\kern-.025em b}\kern-.08em
    T\kern-.1667em\lower.7ex\hbox{E}\kern-.125emX}}

\newcommand{\SpykerHomPlacementDrop}{9.93}
\newcommand{\SpykerHetPlacementDrop}{11.06}

\newcommand{\PrimaryHomHierBal}{74.73}

\newcommand{\PrimaryHomSpyBal}{66.13}

\newcommand{\PrimaryHetHierBal}{66.61}

\newcommand{\PrimaryHetSpyBal}{62.93}

\newcommand{\PopulationBalancedHier}{29.68}

\newcommand{\PopulationHierPlacementDelta}{+0.00}
\newcommand{\PopulationHierPlacementSD}{0.01}

\newcommand{\LearningRateAblationDelta}{+12.29}
\newcommand{\LearningRateAblationSD}{1.01}

\newcommand{\LearningRateAblationConcentratedDelta}{+2.49}
\newcommand{\LearningRateAblationConcentratedSD}{4.34}

\newcommand{\ModelPayloadBytes}{2{,}481{,}448}
\newcommand{\ClientCycleSeconds}{0.81703}
\newcommand{\HierRoundSeconds}{1.41406}
\newcommand{\HierExpectedUpdates}{42}
\newcommand{\SpykerExpectedUpdates}{73}

\newcommand{\ReconstructedCompletedFloorPct}{77.81}

\newcommand{\AlphaBalRecip}{0.0121}
\newcommand{\AlphaConRecip}{0.0049}
\newcommand{\AlphaBalRel}{0.3033}
\newcommand{\AlphaConRel}{0.2387}
\newcommand{\StaleMeanClientLR}{0.00976}
\newcommand{\WeightedConRel}{58.31}
\newcommand{\WeightedRelTimeDelta}{+4.10}

\newcommand{\WeightedRelTimeDeltaSD}{0.98}
\newcommand{\WeightedRelWorkDelta}{-4.13}

\newcommand{\WeightedRelWorkDeltaSD}{0.76}

\newcommand{\StaleBalDeltaAbs}{9.25}
\newcommand{\StaleBalDeltaSD}{1.11}

\newcommand{\StaleConDeltaAbs}{25.10}
\newcommand{\StaleConDeltaSD}{1.17}

\newcommand{\RefRecipTimeDeltaAbs}{20.35}
\newcommand{\RefRecipTimeDeltaSD}{0.81}

\newcommand{\RefRelTimeDeltaAbs}{4.75}
\newcommand{\RefRelTimeDeltaSD}{0.83}

\newcommand{\RefRecipWorkDeltaAbs}{28.58}
\newcommand{\RefRecipWorkDeltaSD}{0.71}

\newcommand{\RefRelWorkDeltaAbs}{3.48}
\newcommand{\RefRelWorkDeltaSD}{0.54}

\begin{document}

\title{FedSim: Topology-Aware Simulation of Geo-Distributed Federated Learning}

\author{
\begin{tabular}{ccc}
\begin{tabular}{c}
\textbf{Deniz Altunkapan}\\
\textit{University of Stuttgart}\\
Stuttgart, Germany\\
deniz@altunkapan.de
\vspace{0.5cm}

\end{tabular}
&
\begin{tabular}{c}
\textbf{Maximilian Peresunchak}\\
\textit{University of Stuttgart}\\
Stuttgart, Germany\\
max.peresunchak@gmail.com
\vspace{0.5cm}
\end{tabular}
&
\begin{tabular}{c}
\textbf{Viorel Tsigos}\\
\textit{University of Stuttgart}\\
Stuttgart, Germany\\
viorel.tsigos@gmail.com
\vspace{0.5cm}
\end{tabular}
\\[1em]
\multicolumn{3}{c}{
\begin{tabular}{cc}
\begin{tabular}{c}
\textbf{Nico Reng}\\
\textit{University of Stuttgart}\\
Stuttgart, Germany\\
n.reng99@gmail.com
\end{tabular}
\hspace{0.5cm}
&
\hspace{0.5cm}
\begin{tabular}{c}
\textbf{Silas Aidam}\\
\textit{University of Stuttgart}\\
Stuttgart, Germany\\
silas@aidmann.com
\end{tabular}
\end{tabular}
}
\end{tabular}
}

\maketitle
\pagestyle{plain}
\raggedbottom

\begin{abstract}
In federated learning, clients train a model together by sharing
updates with servers while keeping their data local. When servers
operate across regions, their coordination protocol affects how
much training they complete by a given deadline. We present
FedSim, a discrete-event simulation framework for comparing
hierarchical and asynchronous federated learning. Researchers
specify client placement and network conditions in a graph editor.
FedSim records when updates reach each server and evaluates
the regional models separately.
We use these records to study how asynchronous servers weight
updates that become stale as the server model changes during
local training. In a controlled CIFAR-10 study with 140 of
200 clients on one server,
normalizing staleness by each server's client count raised mean
test accuracy by \StaleConDeltaAbs\ percentage points over
reciprocal weighting. The mean update weight rose 48.4-fold.
On the largest server, each rule assigned a constant weight
once all its clients had reported. We therefore cannot separate
the effect of normalization from that of taking larger steps.
Without bandwidth contention, asynchronous training with normalized
staleness led hierarchical training by \RefRelTimeDeltaAbs\ points
at 300 simulated seconds. At equal update counts, hierarchical
training led by \RefRelWorkDeltaAbs\ points.
In an exploratory study with three classes per client, we lowered
the server learning rate. Averaged over three seeds, accuracy
rose in Hong Kong, which served 70\% of clients, and fell in
the other three regions. The overall gain was 5.45 points with
client weighting and 0.39 points with equal server weights.
\end{abstract}


\section{Introduction}
Federated learning (FL) enables multiple clients to train a model
on their local data by exchanging model updates with a coordinating
server~\cite{mcmahan2017}. In geographically distributed deployments,
the time required to exchange these updates depends on the network
connections between clients and servers~\cite{kairouz2021}. Hierarchical
approaches reduce communication across regions by aggregating client
updates at nearby edge servers before forwarding the resulting models
to a central coordinator~\cite{abad2020,liu2020hierfavg}. In asynchronous
approaches such as Spyker~\cite{zuo2024}, regional servers incorporate
client updates as they arrive and periodically exchange their models.

While a hierarchical coordinator waits for the last region to
complete a round, an asynchronous server may already have processed
several additional updates. An accuracy advantage at a given
deadline may therefore reflect how much training each protocol
has completed.

When each region has its own model, the choice of average also
matters. Averaging four regional accuracies gives each server a
weight of 25\%, even if one serves 70\% of the clients. An
improvement there can affect most clients yet have little
influence on the server mean.

We developed FedSim to examine both effects under controlled
network conditions. Our contributions are as follows.
\begin{itemize}
\item FedSim represents a deployment as an editable graph.
Hierarchical and asynchronous training share a discrete-event
scheduler and the same models of computation and communication.
\item FedSim links each saved model, or \emph{checkpoint}, to
the run configuration and preceding events. This lets us trace
which updates a server received and how it weighted them.
\item We use these records to compare two staleness rules and
evaluate both protocols at equal simulated time and equal update counts.
Under label skew, we compare regional accuracies with averages
that give equal weight to each server or to each client.
\end{itemize}

\section{Background}
\label{sec:background}
\subsection{Aggregation in Multi-Server Federated Learning}
In federated averaging (FedAvg), each participating client receives a
copy of the current model, trains it on local examples and returns the
updated model to the coordinator. The coordinator computes a weighted
average of the client models, typically weighting each client's
contribution by its number of training examples~\cite{mcmahan2017}.
Hierarchical FL (HierFL) distributes this computation over two tiers.
Each edge server first aggregates the models of its clients. The
coordinator then combines the regional models. With synchronous
aggregation, a delay at any one of the participating servers can
delay the next global round.

In asynchronous FL, the server may update its model several times while
a client trains on an earlier version. The difference between the
version sent to the client and the current version at the time of
aggregation is referred to as \emph{staleness}. For example, an update
computed on version 10 has a staleness of four if it arrives when the
server is at version 14. Staleness weighting reduces the influence of
updates computed on older versions~\cite{xie2019fedasync}. In
asynchronous stochastic gradient descent, Zhang \textit{et
al.}~\cite{zhang2016staleness} reduce the learning rate for older
gradients.

\subsection{Simulated Time and Training Progress}
We distinguish between the \emph{virtual time} elapsed in the simulated
deployment and the \emph{wall-clock time} required to execute the
simulation on a host. Virtual time accounts for the configured
training and communication delays. Changing the host hardware can
affect wall-clock time without changing these delays.

We measure \emph{delivered work} by the number of client updates
received for aggregation. An update may cover several passes, or
\emph{epochs}, over a client's local data. We therefore also report
the number of examples and local epochs per update.
Equal-time comparisons show which protocol reaches higher accuracy
by the same deadline. Comparing at equal update counts helps
separate this result from the effect of processing more updates.

\section{Related Work}
\label{sec:related}
\subsection{Federated Learning Frameworks}
\looseness=1 Flower supports deployments across heterogeneous devices~\cite{flower},
whereas FLSim and TensorFlow Federated provide abstractions for
implementing and evaluating learning strategies~\cite{flsim,tff}. LEAF
provides datasets for federated settings~\cite{caldas2018leaf}. Other
frameworks, including FedML, FedScale and FederatedScope, support
benchmarking across workloads and system
configurations~\cite{he2020fedml,lai2022fedscale,xie2023federatedscope}.
FLUTE focuses on simulation throughput~\cite{flute2022}, and Pollen
schedules clients according to available resources~\cite{sani2023}. The
pfl-research framework also supports privacy
accounting~\cite{granqvist2024}. Varnio's software
package~\cite{varniofedsim} and the aggregation method of Palihawadana
\textit{et al.}~\cite{palihawadana2022} also use the name FedSim.

Nguyen \textit{et al.}~\cite{nguyen2022fedbuff} and Huba
\textit{et al.}~\cite{huba2022papaya} investigate asynchronous FL
with buffered aggregation. A coordinator collects multiple updates
before applying them to a shared model. Async-HFL aggregates
updates asynchronously at both gateways and the cloud~\cite{yu2023}.
In the Spyker architecture we study, regional servers exchange
models directly while continuing to process client updates~\cite{zuo2024}.

\subsection{Network Topology and Monitoring}
Fedstellar provides a web interface for deploying and monitoring
a federation of physical or virtual nodes~\cite{fedstellar2024}.
Now called NEBULA, it supports several network topologies~\cite{nebula}.
Compagnucci \textit{et al.}~\cite{compagnucci2025} use Flower to
compare FL architectures in AP4Fed. FLGo supports extensions
through simulation plugins~\cite{wang2023flgo}. In FLsim, a framework
distinct from Meta's FLSim, Mukherjee \textit{et al.}~\cite{mukherjee2025}
separate the specification of the topology, aggregation and consensus
rules from the underlying learning library.

For packet-level simulation, ns3-fl couples an FL simulator
with ns-3~\cite{ekaireb2022}. FedSim computes delays for each
transfer independently, so concurrent uploads do not compete
for bandwidth at the receiving server.

Production FL systems log how often and how long clients
train~\cite{bonawitz2019}. FedSim links each regional checkpoint to
the updates that preceded it. We can therefore compare models
at a common deadline or after the same number of updates.

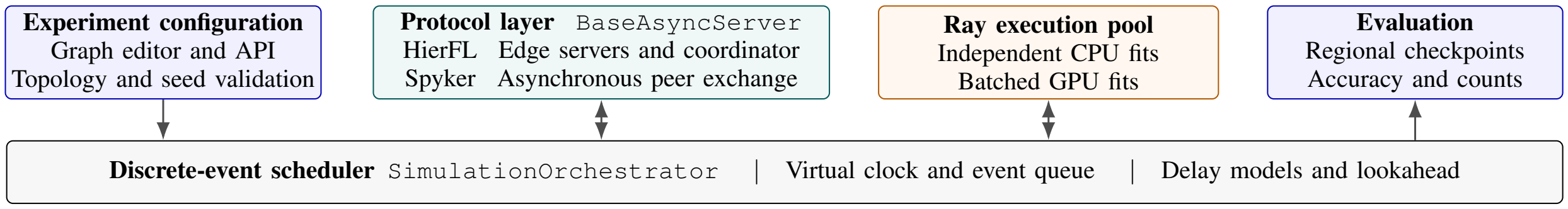
\begin{figure*}[t]
\centering
\resizebox{\linewidth}{!}{%
\begin{tikzpicture}[font=\footnotesize,
  module/.style={draw=#1!70!black,fill=#1!6,rounded corners=2pt,
    minimum height=10.4mm,align=center,inner sep=2pt},
  flow/.style={-Latex,semithick,draw=black!70}]
\node[module=blue,minimum width=35mm] (graph) at (0,0)
  {\textbf{Experiment configuration}\\Graph editor and API\\Topology and seed validation};
\node[module=teal,minimum width=51mm] (protocol) at (4.9,0)
  {\textbf{Protocol layer} \enspace\texttt{BaseAsyncServer}\\HierFL \enspace Edge servers and coordinator\\Spyker \enspace Asynchronous peer exchange};
\node[module=orange,minimum width=38mm] (worker) at (9.9,0)
  {\textbf{Ray execution pool}\\Independent CPU fits\\Batched GPU fits};
\node[module=blue,minimum width=33mm] (eval) at (14,0)
  {\textbf{Evaluation}\\Regional checkpoints\\Accuracy and counts};
\node[module=black,fill=black!3,minimum width=174mm,minimum height=7mm] (engine) at (6.95,-1.34)
  {\textbf{Discrete-event scheduler}\enspace\texttt{SimulationOrchestrator}
   \quad$\vert$\quad Virtual clock and event queue \quad$\vert$\quad Delay models and lookahead};
\draw[flow] (graph.south) -- (graph.south |- engine.north);
\foreach \x in {protocol,worker}
  \draw[flow,Latex-Latex] (\x.south) -- (\x.south |- engine.north);
\draw[flow] (eval.south |- engine.north) -- (eval.south);
\end{tikzpicture}}
\caption{FedSim architecture. Server implementations determine how to aggregate updates.
The scheduler controls when a worker's result becomes available to the
server. Evaluations use the coordinator model in HierFL and one model
per regional server in asynchronous FL.}

\label{fig:fedsim-architecture}
\end{figure*}

\subsection{Label Skew and Regional Accuracy}
Label skew can substantially reduce the accuracy of federated
models~\cite{zhao2018noniid}. Average performance can also hide
differences between clients, which has motivated fairness-aware training
objectives~\cite{mohri2019agnostic,li2020fair}. We do not propose a new
objective but report how the choice of average changes the assessment of
regional models.

\section{System Design}
\label{sec:design}
\subsection{Network Specification and Experiment Configuration}
FedSim represents a deployment as a graph whose nodes correspond to
servers or groups of clients (\figref{fig:fedsim-architecture}).
The nodes specify compute capacity and bandwidth, while the links
specify latency, jitter and packet loss. The graph editor checks
connectivity, including whether each edge server can reach the
coordinator in HierFL. The backend validates the topology and
parameter ranges for submissions through both the editor and the API.

Before scheduling a run, FedSim stores the configuration and its
checksum independently of subsequent edits to the graph. The node
order and random seed determine how data partitions are assigned to
clients. The seed also determines the initial model weights, while
each client and server uses a separate random stream for delays.
The dashboard associates this configuration with the recorded
events, learning curves and checkpoints.

\subsection{Execution on a Single Host}
FedSim uses \href{https://flower.ai/docs/datasets/}{Flower Datasets} to
partition the data and PyTorch for training. Ray~\cite{moritz2018ray}
maintains a persistent process for each server and a fixed pool of
workers for client training. For each training task, referred to as a
\emph{fit}, a worker loads the corresponding model and client partition
and initializes a new stochastic gradient descent (SGD) optimizer.
Reusing workers bounds the number of models trained concurrently,
although memory consumption for data and pending transfers still
increases with the number of clients.

\subsection{Scheduling Independent Training Tasks}
Both engines implement \texttt{BaseAsyncServer}. Serv\-ers handle
client updates and messages from other servers, then return
events to the scheduler. Researchers can test new server-side
aggregation rules without changing the scheduler or delay models.
The two staleness rules in Section~\ref{sec:engines}, for example,
differ only in how the server weights a client update.

The scheduler advances the virtual clock in event order.
HierFL often starts many fits at once. In asynchronous FL, small
differences in link delays can give each fit a distinct start
time. Waiting for each fit to finish before processing the next
event would serialize independent tasks.

FedSim uses conservative lookahead from parallel discrete-event
simulation (PDES)~\cite{chandy1979,fujimoto1990}. After a client's first
fit, the scheduler knows its partition size and the model size. For
subsequent fits it computes the duration $\Delta t$ from the delay model
and a synchronized copy of the client's random stream. It inserts a
placeholder for the update at $t+\Delta t$ and passes the same duration
to the worker. With the delivery time reserved, the scheduler can
process earlier events while training is still pending. When it reaches
the scheduled delivery, it waits for the trained weights before passing
them to the server.

The following rule applies to fits of known duration, where
$T$ denotes the simulation horizon.

\begin{center}
\begin{minipage}{0.96\columnwidth}
\footnotesize
\hrule
\smallskip
\textbf{On fit request} at time $t$ for client $c$\\
\hspace*{1em}Reserve update $u$ at $t+\Delta t$ in the event queue.\\
\hspace*{1em}\textbf{if} $t+\Delta t \le T$ \textbf{then}\\
\hspace*{2em}Submit the CPU fit or queue the GPU fit for $u$.\\
\textbf{On delivery} of pending update $u$\\
\hspace*{1em}\textbf{if} $u$ is queued \textbf{then} execute the pending GPU batch.\\
\hspace*{1em}Resolve the result for $u$ and pass it to the server.\par
\smallskip
\hrule
\end{minipage}
\end{center}
GPU workers cache data on the device and train up to 16 clients together
by default with
\href{https://docs.pytorch.org/docs/stable/generated/torch.func.vmap.html}{\texttt{vmap}}.
Masks exclude padding and freeze finished clients' weights. Loss-based
early stopping would invalidate the predicted completion time.

\section{Execution and Learning Models}
\label{sec:engines}
\subsection{Hierarchical Engine}
Our HierFL implementation follows the two-tier design of
HierFAVG~\cite{liu2020hierfavg}. Let $w_c$ be the model trained on
$n_c$ examples by client $c$. Edge $e$ serves clients $C_e$ with
$N_e=\sum_{c\in C_e} n_c$ examples. The coordinator weights each
edge by its share of the total $N=\sum_e N_e$. With one edge round
per global round, this gives the same average as combining all
client models directly,
\begin{equation}
 \sum_e\frac{N_e}{N}\left(\sum_{c\in C_e}\frac{n_c}{N_e}w_c\right)
 =\sum_c\frac{n_c}{N}w_c.
 \label{eq:regrouping}
\end{equation}
We use~\eqref{eq:regrouping} to verify that reassigning clients
to edge servers leaves the aggregate unchanged up to rounding
when the client updates are identical. In a separate Geo-4R
experiment, clients train a second round on their regional average
before global aggregation. The identity no longer applies in this case.

\subsection{Spyker-Inspired Asynchronous Engine}
Each server keeps an integer model age $a_s$, initially zero.
A client receives a copy at age $a_c$ and returns its trained model
$v_c$. The server updates its model $w_s$ by moving a fraction
$\alpha_c$ of the way toward $v_c$. The server learning rate
$\eta_s$ sets the maximum fraction. Under \emph{reciprocal weighting},
each additional unit of staleness increases the denominator by one,
\begin{equation}
 \begin{aligned}
 \alpha_c&=\frac{\eta_s}{1+\max(0,a_s-a_c)},\\
 w_s&\leftarrow(1-\alpha_c)w_s+\alpha_c v_c.
 \end{aligned}
 \label{eq:client-blend}
\end{equation}
The server then increments $a_s$ by one. This is the polynomial
staleness rule in FedAsync with exponent one~\cite{xie2019fedasync}.

\paragraph{Dependence on server population}
Suppose $K$ equally fast clients return in a fixed order without
peer exchanges. We call one pass through this order a \emph{wave}.
Between two returns from the same client, the server processes
$K-1$ other updates. Even with negligible network delay, the
returning update has weight $\eta_s/K$, at most $1/K$ for
$\eta_s\leq 1$ (0.02 with 50 clients). At $\eta_s=0.6$, the weight
is about 0.009 with 70 clients and 0.060 with ten.

The \emph{wave-relative} rule divides the age gap by the number of
clients $|C_s|$ assigned to the server,
\begin{equation}
 \alpha_c=\frac{\eta_s}{1+\max(0,a_s-a_c)/|C_s|}.
 \label{eq:relative-staleness}
\end{equation}
The weights become 0.302 and 0.316. This narrowing of the gap
assumes a fixed arrival order and no peer exchanges.

\paragraph{Exchanges between servers}
As in Spyker~\cite{zuo2024}, a token authorizes peer exchanges. In
FedSim it visits servers in registration order, starting with the first.
The holder initiates an exchange if reported ages differ by at least
$h_{\mathrm{inter}}$ or its age has advanced by $h_{\mathrm{intra}}$
since the last exchange. Otherwise, it passes the token with a 1\,s
delay. During an exchange each server incorporates a snapshot from each
peer while clients keep training. For a peer of age $a_p$, the weight is
\begin{equation}
 \alpha_p=\frac{\eta_s}{1+\exp[-\psi(a_p-a_s)/\max(1,a_s)]}.
 \label{eq:peer-blend}
\end{equation}
Here $\psi$ controls sensitivity to age differences. The server
also blends the ages with weight $\alpha_p$, rounds the result
and keeps the larger of that value and its current age. A peer can
thus age pending client updates by several steps under either rule.

\subsection{Delay Models}
A client that trains for $E$ epochs on $n$ examples processes $nE$
examples at a rate of $\phi_c$ examples per virtual second. We scale
the workload by $\kappa$ and add random variation with standard
deviation $\sigma_c$ seconds. The training time in virtual seconds is
\begin{equation}
t_{\mathrm{train}}=\max\!\left(10^{-6},\,nE\kappa/\phi_c+\mathcal{N}(0,\sigma_c)\right).
\label{eq:train-total}
\end{equation}
For each transfer, FedSim samples packet loss $p_{ij}$ and latency
$\lambda_{ij}$ (ms) from link-specific normal distributions. Jitter
is the standard deviation of latency. Given the sender's upload rate
$u_i$ and the receiver's download rate $d_j$ in Mbps, transferring
$m$ bytes takes $t_{\mathrm{net}}$ virtual seconds,
\begin{equation}
\begin{aligned}
t_{\mathrm{net}}={}&\frac{8m}{10^6\min(u_i,d_j)\max(0.001,1-p_{ij})}\\
&+\max\!\left(0,\lambda_{ij}/1000\right).
\end{aligned}
\label{eq:total-delay}
\end{equation}
The slower of the two endpoints limits each transfer. Loss reduces
the effective data rate. We omit framing overhead, shared queues
and server processing delays. In particular, simultaneous uploads
can each use the full receiving bandwidth.

When events have the same timestamp, the order in which workers
finish can affect which update the server processes first. In
\emph{parent order}, FedSim waits for all events at that timestamp
and queues their follow-up events in the order of the original
requests. This removes one source of variation between runs.

\section{Experimental Setup}
\label{sec:evaldesign}
\tabref{tab:cohorts} lists 223 runs, including four timings and seven
capacity probes but not eight exploratory runs (seeds 52--53).
Geo-4R extends the controlled comparisons to heterogeneous links
and label skew. We analyze groups separately because workloads,
seeds, durations and software revisions differ.

\begin{table}[!t]
\centering
\caption{Runs and virtual time limits. Unless indicated, runs use four regional servers.
HierFL adds a coordinator. Each run counts once.}
\label{tab:cohorts}
\setlength{\tabcolsep}{3pt}
\begin{tabular}{lrrrr}
\hline
Study & Clients & Seeds & Time & Runs \\
\hline
Staleness confirmation &200&54--58&300\,s&20\\
HierFL references &200&54--58&520\,s&5\\
Reference grid &200&42--44&60\,s&12\\
Feedback sensitivity &200&42--44&60\,s&6\\
Policy validation &200&45--46&60\,s&36\\
Policy confirmation &200&47--51&120\,s&40\\
\hline
Geo-4R IID &100&42--44&180/540\,s&30\\
Geo-4R label skew &100&42--44&180/540\,s&24\\
Geo-4R feedback &100&42--44&120\,s&15\\
\hline
Network sensitivity &6&42--44&300\,s&24\\
Runtime (3 servers) &60&42&40\,s&4\\
Capacity probes &500--2,000&42&2\,s&7\\
\hline
\end{tabular}
\end{table}

\begin{table}[t]
\centering
\caption{Geo-4R client links and compute profiles. Rates are upload/download
in Mbps, delays and jitter in ms, compute speed in examples per virtual second
and training noise SD in seconds.}
\label{tab:geo-links}
\setlength{\tabcolsep}{3pt}
\begin{tabular}{lrrrr}
\hline
Region & Rates & Delay & Loss & $\phi_c$ ($\sigma_c$)\\
\hline
Hong Kong & 50/100 & $12\pm2$ & 0.1\% & 500 (0.05)\\
Paris & 50/100 & $10\pm2$ & 0.1\% & 500 (0.05)\\
California & 50/100 & $14\pm2$ & 0.1\% & 500 (0.05)\\
Sydney & 10/25 & $35\pm5$ & 1.0\% & 300 (0.10)\\
\hline
\end{tabular}
\end{table}

\subsection{Workload and Evaluation}
We train a convolutional neural network (CNN) with three blocks (32, 64
and 128 channels) and fully connected layers of 256 and 10 units on
CIFAR-10~\cite{krizhevsky2009}. Each client sets aside 20\% of its
images for validation and trains on the rest in batches of 32 with
initial learning rate $\eta_0=0.01$, momentum 0.9 and weight decay
$10^{-4}$. Paired runs use the same seed and partitioning scheme to
initialize the model and assign training data.

We evaluate the HierFL coordinator and each asynchronous server
on the same 10,000 test images. Averaging asynchronous model
parameters would add a final synchronization step absent from
the protocol. We therefore average the accuracies $A_s$ of the
models available to clients, weighting each server equally
($A_{\mathrm{srv}}=\sum_s A_s/S$ for $S$ servers) or by its client
count ($A_{\mathrm{cli}}=\sum_s |C_s|A_s/\sum_s |C_s|$).

We report the mean and sample standard deviation (SD) of paired
differences in percentage points across seeds. Each seed contributes
one pair, regardless of the number of servers or checkpoints.

\subsection{Controlled 200-Client Studies}
To isolate the effect of placement from differences in link speed,
we assign 200 clients to four servers in groups of 50/50/50/50 or
140/20/20/20, keeping the coordinator and peer topologies fixed.
All nodes can send and receive at 100\,Mbps. Delays are 10\,ms
on client links and 100\,ms between servers. We disable packet
loss and jitter throughout. Only selected policies add random
variation to training time.

Each client trains for one epoch on 200 independent and identically
distributed (IID) examples and holds out 50 more. We set $\phi_c=500$
and $\kappa=1$. Asynchronous servers use $\eta_s=0.6$, $\psi=1.5$,
$\eta_{\min}=10^{-6}$,
$h_{\mathrm{inter}}=5$ and $h_{\mathrm{intra}}=4$. We require
every server to complete at least one peer exchange.

\paragraph{Validation and confirmation}
In the first 60\,s runs (seeds 42--44), we compared HierFL with
an asynchronous reference that used reciprocal weighting and
the unscaled penalty $\beta=0.05$. Before seeing the first
asynchronous result, we planned a test without feedback. We
added concentrated placement to the plan before running that test.

We compared the nine policies listed in the ancillary file
\texttt{anc/README.txt} on held-out client data at seeds 45--46.
The selected policy, \texttt{fixed}, combines relative decay
(Section~\ref{sec:feedback-design}), reciprocal weighting and an
automatic threshold $h_{\mathrm{inter}}=200/(5\cdot4)=10$.
It adds the weighted change from the model sent to the client,
$w_s\leftarrow w_s+\alpha_c(v_c-w_c^{\mathrm{sent}})$.
We compared this policy with the reference and HierFL on five new
seeds (47--51), including controls with one server or one client group.

Small update weights during policy validation prompt\-ed a separate
comparison of the staleness rules with full models, relative decay
and identical exchange thresholds. Before seeing the eight exploratory
results (seeds 52--53), we specified all 20 confirmation runs
(seeds 54--58) and the primary outcome, test accuracy at 300\,s
under concentrated placement.

We planned ten HierFL runs before seeing any confirmation
results. After the first asynchronous result, we deferred the
five balanced runs to meet a fixed training deadline. We verified
configuration hashes and HierFL updates per client at 300\,s (212)
and 520\,s (367). The policy and staleness studies used parent
order. Earlier experiments used worker completion order.

\subsection{Four-Region Deployment (Geo-4R)}
\label{sec:geo-method}
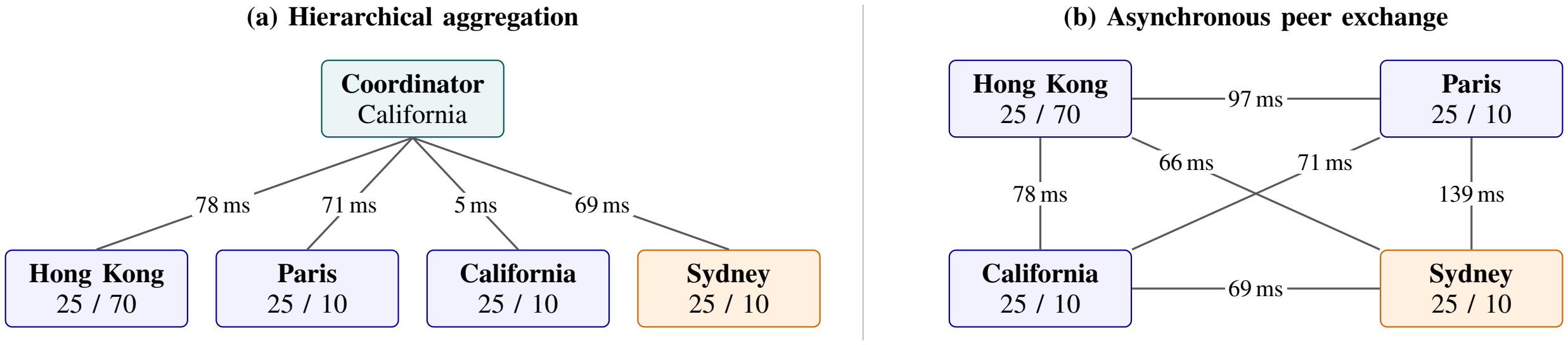
\begin{figure*}[t]
\centering
\begin{tikzpicture}[font=\footnotesize,
  site/.style={draw=blue!60!black,fill=blue!5,rounded corners=2pt,
     align=center,minimum width=19mm,minimum height=8mm,inner sep=2pt},
  slow/.style={site,draw=orange!80!black,fill=orange!12},
  link/.style={draw=black!65,semithick},
  delay/.style={fill=white,inner sep=1pt,font=\scriptsize}]
\node[font=\footnotesize\bfseries] at (3.3,3.35) {(a) Hierarchical aggregation};
\node[font=\footnotesize\bfseries] at (12.1,3.35) {(b) Asynchronous peer exchange};
\draw[black!25] (8,0) -- (8,3.5);
\node[site,fill=teal!8,draw=teal!70!black] (c) at (3.3,2.52)
  {\textbf{Coordinator}\\California};
\foreach \key/\city/\x/\d/\clients in {h/Hong Kong/0/78/70,p/Paris/2.2/71/10,a/California/4.4/5/10}{
  \node[site] (\key) at (\x,0.54) {\textbf{\city}\\25 / \clients};
  \draw[link] (c.south) -- node[delay,pos=.6]{\d\,ms} (\key.north);
}
\node[slow] (s) at (6.6,0.54) {\textbf{Sydney}\\25 / 10};
\draw[link] (c.south) -- node[delay,pos=.6]{69\,ms} (s.north);
\node[site] (hk) at (9.85,2.52) {\textbf{Hong Kong}\\25 / 70};
\node[site] (pa) at (14.35,2.52) {\textbf{Paris}\\25 / 10};
\node[site] (ca) at (9.85,.54) {\textbf{California}\\25 / 10};
\node[slow] (sy) at (14.35,.54) {\textbf{Sydney}\\25 / 10};
\draw[link] (hk) -- node[delay]{97\,ms} (pa);
\draw[link] (hk) -- node[delay]{78\,ms} (ca);
\draw[link] (pa) -- node[delay]{139\,ms} (sy);
\draw[link] (ca) -- node[delay]{69\,ms} (sy);
\draw[link] (hk.south east) -- node[delay,pos=.22]{66\,ms} (sy.north west);
\draw[link] (pa.south west) -- node[delay,pos=.22]{71\,ms} (ca.north east);
\end{tikzpicture}
\caption{Geo-4R server topologies. Each pair of counts indicates the
number of clients under balanced and concentrated placement,
respectively. Labels on links give one-way delays. Sydney has 25\,Mbps
in each direction, compared with 100\,Mbps at the other servers.}
\label{fig:geo-topology}
\end{figure*}

Geo-4R uses the four regions and two client distributions
from Spyker~\cite[Tables~4 and~7]{zuo2024}. We place 25 clients
in each region or assign 70 to Hong Kong and ten to each
other region. Both protocols use the same client links
(\tabref{tab:geo-links}) but differ in how the regional servers
communicate (\figref{fig:geo-topology}).

We approximate one-way peer delays as half the interregional
delays in Spyker~\cite[Table~4]{zuo2024}, rounded to milliseconds.
We add 4--7\,ms of jitter and 0.2--0.4\% packet loss.
The token starts in Hong Kong and visits Paris, California and Sydney in turn.

Clients train for two epochs per update. In the IID setting, each
trains on 400 images sampled from ten classes. Under \emph{label skew},
each client has three classes. Both the classes and partition sizes
can vary.

The asynchronous servers aggregate full models with
$h_{\mathrm{inter}}=5$, $h_{\mathrm{intra}}=10$, $\psi=1.5$,
$\eta_{\min}=10^{-6}$ and relative feedback decay ($\beta=0.05$)
unless otherwise specified. For each placement and data distribution,
we compare HierFL with reciprocal and wave-relative weighting at
$\eta_s=0.6$ using seeds 42--44. On IID data, we also evaluate
HierFL with two edge rounds and, for concentrated placement,
reciprocal weighting at 1.0 and wave-relative weighting at 0.05.
Under label skew we also test wave-relative weighting at
$\eta_s=0.1$ in both placements. We treat this as exploratory
since the archive does not document how 0.1 was selected.

We evaluate all configurations at 180\,s and extend standard
HierFL to 540\,s to approximate the asynchronous update count.
A separate 120\,s experiment varies feedback strength on IID
data with concentrated placement, wave-relative weighting and
unscaled decay at $\eta_s=0.6$.

\paragraph{Post hoc analysis of regional models}
Under label skew, we paired wave-relative runs at $\eta_s=0.6$
and 0.1 by seed and placement. We checked configurations and
compared client and peer update counts per server every 30\,s.
We use logged accuracies through 150\,s and final scores at
180\,s, where the two sources differ by at most one test image
per model. Since the lowest-scoring region can vary, we compute
the minimum, maximum and range within each run before averaging.

\subsection{Learning-Rate Feedback}
\label{sec:feedback-design}
The server learning rate $\eta_s$ controls how much a returned model
changes the server. A separate \emph{client learning rate} controls
how far each SGD step moves the model during local training. In the
Spyker-inspired feedback rule, a client that completes more updates
than its peers takes smaller steps on its next fit. Let $u_c$ count
its updates and $\bar u_s$ be the mean among active clients on the
same server. The penalty $\beta$ reduces the base rate $\eta_0$,
subject to a minimum $\eta_{\min}$,
\begin{equation}
\eta_c^{\mathrm{next}} =
\begin{cases}
\eta_0, & u_c < \bar u_s,\\
\max\{\eta_{\min},\eta_0-\beta(u_c-\bar u_s)\}, & u_c \geq \bar u_s.
\end{cases}
\label{eq:client-lr-feedback}
\end{equation}
We call reaching the minimum \emph{clipping}. For $\beta>0$ this happens
at a lead of $d=(\eta_0-\eta_{\min})/\beta$ updates. Once all clients
have participated, consider a new wave starting with equal counts. After
$j$ of $K$ clients return, the mean count has risen by $j/K$, while the
returning client's count has risen by one. Its lead is $1-j/K$. The
number of clients assigned the minimum rate in that wave is therefore
\begin{equation}
 F(K)=\max\{0,\left\lfloor K(1-d)\right\rfloor\}.
 \label{eq:wave-floor}
\end{equation}

The ratio $\rho=\beta/\eta_0$ explains why a penalty can behave
differently across workloads. Zuo \textit{et al.}~\cite{zuo2024} list
$\beta=0.05$ and an initial client learning rate of 0.5 in Table~2 but
report an initial rate of 0.05 in Section~6.1. Our reference runs use
the same penalty with a fixed base rate of $\eta_0=0.01$, so $\rho=5$
and $d=0.19998$. Even a client ahead by 0.2 updates reaches the minimum.
Equation~\eqref{eq:wave-floor} gives $F(50)=40$, $F(20)=16$ and
$F(140)=112$, or 160 clients per wave in either placement.
\emph{Relative decay} multiplies the penalty by $\eta_0$ before applying
it. The threshold rises to about 20 updates, beyond the lead possible in
one regular wave. Setting $\beta=0$ disables feedback.

\subsection{Network and Capacity Tests}
To examine sensitivity to link speed, we use six clients on three
servers (2/2/2 or 4/1/1). This test uses the CNN, SGD, compute and
asynchronous settings from the controlled 200-client studies, with
$\beta=0.05$ and an 80/20 split of IID CIFAR-10 data. On heterogeneous
links, client upload rates are 100/10/2\,Mbps and download rates are
100/20/5\,Mbps. The three servers have 100/25/10\,Mbps in each
direction. Client delays are 10/40/100\,ms and server links add 100\,ms.

Finally, we test whether FedSim can handle 500--2,000 clients
on four servers with uniform links for two virtual seconds.

\subsection{Execution Environments}
The controlled studies used CPU-only Linux containers on a
Ryzen 7\,3800X before FedSim supported lookahead or GPU batching.
With 16 single-threaded workers, processing 73,400 updates took
108--125\,min for asynchronous training (300 virtual seconds)
and 97--98\,min for HierFL (520 virtual seconds). Asynchronous
runs averaged 114.5\,min. The two methods processed 10.7 and
12.5 updates per wall-clock second and used up to 12.4 and
12.0\,GiB of container memory, respectively.

Geo-4R ran on a host with 12 virtual CPUs, 52\,GiB of RAM and
an NVIDIA L4. We exclude six earlier benchmark timings on this host
(four CPU, two GPU) because all four CPU logs show GPU memory use
without identifying the processes responsible.

On Google Colab, we ran each engine once with two CPU workers
and once with one NVIDIA T4 worker (IID data, three servers, 20 clients
each, seed 42, one local epoch, 40 virtual seconds). We compare devices
within each engine because client latencies and compute speeds varied
by server and protocol. All runs used lookahead, so we cannot isolate
its effect. We timed setup, training and periodic evaluation, excluding
downloads, Ray startup and final checkpoint scoring.

\section{Results}
\label{sec:eval}
We first compare the two staleness rules and then test whether the lead
over HierFL holds at equal work. Next, we examine what the average
across servers hides under label skew. The remaining experiments cover
learning rates, network conditions and the simulator itself.

\subsection{Staleness Weighting and Client Placement}
\label{sec:staleness-results}
% Generated by scripts/generate_staleness_followup.py from verified archives.
\begin{table}[t]
\centering
\caption{Test accuracy (\%) at 300\,s, mean $\pm$ SD over seeds 54--58. Gain is the paired difference in percentage points. HierFL reaches equal work at 520\,s.}
\label{tab:staleness-followup}
\setlength{\tabcolsep}{3pt}
\begin{tabular}{lrrr}
\hline
Placement & Reciprocal & Wave-relative & Gain (pp) \\
\hline
50/50/50/50 & 47.66 $\pm$ 0.60 & 56.91 $\pm$ 1.24 & +9.25 $\pm$ 1.11 \\
140/20/20/20 & 33.86 $\pm$ 0.66 & 58.96 $\pm$ 1.12 & +25.10 $\pm$ 1.17 \\
\hline
\multicolumn{4}{l}{HierFL (140/20/20/20)\quad 300\,s: 54.21 $\pm$ 0.98\quad 520\,s: 62.44 $\pm$ 0.91} \\
\hline
\end{tabular}
\end{table}

\begin{figure}[t]
\centering
\includegraphics[width=\columnwidth]{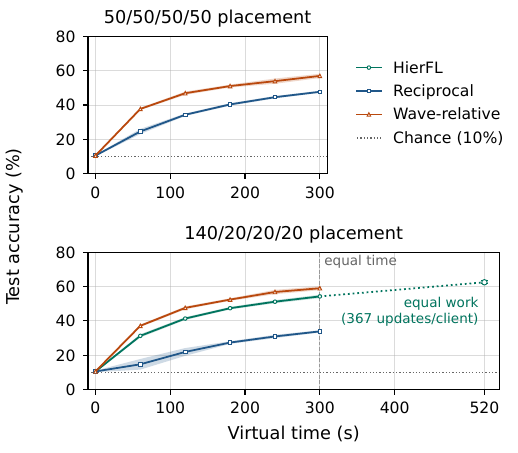}
\caption{Test accuracy over time (mean $\pm$ SD, seeds 54--58).
Asynchronous curves average four servers. The dotted green line
connects the two HierFL evaluations at equal time and equal work.}
\label{fig:staleness-followup}
\end{figure}
How much does the staleness rule matter, and does the answer depend on
where clients are placed? In the 200-client study, wave-relative
weighting outperforms reciprocal weighting for all five seeds
(\tabref{tab:staleness-followup}). At 300\,s, the mean gain is
$\StaleConDeltaAbs\pm\StaleConDeltaSD$ percentage points with 140
clients on one server and $\StaleBalDeltaAbs\pm\StaleBalDeltaSD$ points
with 50 on each. The amount of training does not explain this gain,
since both rules yield 367 updates per client and a mean client learning
rate of \StaleMeanClientLR\ without clipping.

The rules weight client models differently. With 50 clients per
server, every update after the first wave had staleness
49. Each rule therefore applied a single weight $\alpha_c$ to 99.7\% of
updates, \blendpct{0.0120} under reciprocal weighting and
\blendpct{0.3030} under wave-relative weighting. Including the first
wave, the mean weight rose from \blendpct{\AlphaBalRecip} to
\blendpct{\AlphaBalRel} (a factor of 25).

Under concentrated placement, the rules also distribute weight
differently across servers. On the 140-client server, the weights
settled at \blendpct{0.0043} and \blendpct{0.3011} after one wave. On
the 20-client servers, peer exchanges advanced the model age, producing
92 distinct weights per rule. Reciprocal weighting favored these smaller
servers, which assigned 1.46 times the mean weight of the large server
(\blendpct{0.0063} vs.\ \blendpct{0.0043}). Wave-relative weighting
reversed the order, and the large server assigned 3.26 times the mean
weight of the smaller ones (\blendpct{0.3014} vs.\ \blendpct{0.0925}).
Across all updates, the mean weight rose from \blendpct{\AlphaConRecip}
to \blendpct{\AlphaConRel}, a factor of 48.4 before rounding. We cannot
isolate the effect of these larger update weights.

The two rules also respond differently to placement. Moving from
balanced to concentrated placement reduces accuracy by 13.6--14.1 points
across seeds under reciprocal weighting but increases it by 1.6--2.4
points under wave-relative weighting. Geo-4R shows the same pattern with
IID data at $\eta_s=0.6$, where concentrating clients costs
$7.77\pm0.21$ points under reciprocal weighting and adds $1.94\pm0.17$
points under wave-relative weighting. Both rules process the same number
of updates within each placement, so the increase in update count alone
cannot explain this reversal.

The earlier exploratory runs also favored wave-relative weighting
($+27.66$ points concentrated, $+10.90$ balanced). After 367 epochs,
a single centralized run with the same CNN and base learning rate
achieved 77.92\% on the pooled validation images held out from the
clients' training data.

\subsection{Equal Simulated Time and Equal Update Counts}
\label{sec:geo-work}
An asynchronous lead at a fixed deadline may simply reflect more
completed training. We therefore compare the protocols twice, at equal
simulated time and at equal update counts. With 140 clients on one
server, their ranking reverses between the two comparisons for all five
seeds (\figref{fig:staleness-followup}). At 300\,s, asynchronous
training with wave-relative weighting leads HierFL by
$\RefRelTimeDeltaAbs\pm\RefRelTimeDeltaSD$ points. HierFL needs 520\,s
to process the same 73,400 updates, each comprising one epoch over 200
examples. At that point, HierFL leads by
$\RefRelWorkDeltaAbs\pm\RefRelWorkDeltaSD$ points. With reciprocal
weighting, asynchronous training trails HierFL in both comparisons, by
$\RefRecipTimeDeltaAbs\pm\RefRecipTimeDeltaSD$ and
$\RefRecipWorkDeltaAbs\pm\RefRecipWorkDeltaSD$ points, respectively.

The reversal does not depend on how we average the servers. When we
weight them by client count, it again occurs for all five seeds. Mean
accuracy with wave-relative weighting is then \WeightedConRel\%, and the
differences from HierFL average
$\WeightedRelTimeDelta\pm\WeightedRelTimeDeltaSD$ points at equal time
and $\WeightedRelWorkDelta\pm\WeightedRelWorkDeltaSD$ at equal work.

The equal-time comparison does, however, rest on our bandwidth model. In
300\,s, the 140-client server received 51,380 uploads in asynchronous
training and 29,680 in HierFL. At \ModelPayloadBytes\ bytes per upload,
these totals imply 3.40 and 1.96\,Gbps on average. A shared 100\,Mbps
link could sustain neither rate.

Geo-4R lets us repeat the comparison on heterogeneous links, although we
can only approximate equal work there. HierFL has to wait for Sydney in
every round, whereas the other asynchronous servers continue while
Sydney trains. On IID data, HierFL thus completes 24 global rounds
(2,400 updates) in 180\,s in both placements. Asynchronous training
processes 6,842 updates in balanced placement and 7,570--7,571 in
concentrated placement. Two edge rounds per global round raise the
HierFL count to 2,600 updates and yield about one extra point of
accuracy.

Under concentrated placement, wave-relative weighting at $\eta_s=0.6$
achieves 60.42\% accuracy at 180\,s, exceeding HierFL by $11.27\pm0.89$
points. Extending HierFL to 540\,s increases its accuracy to 65.26\%,
$4.85\pm0.56$ points above the asynchronous result at 180\,s. By then,
HierFL has processed 7,200 updates, approximately 5\% more than
asynchronous training in balanced placement and 5\% fewer than in
concentrated placement.

The same reversal appears with three classes per client and concentrated
placement. Wave-relative weighting at $\eta_s=0.1$ exceeds HierFL by
$4.66\pm1.32$ points at 180\,s and falls $5.37\pm1.76$ points below the
540\,s result. Here the update counts are harder to compare. The
asynchronous servers receive 7,587--7,591 updates and HierFL
7,000--7,100, but partition sizes differ, so each update may involve a
different number of SGD steps.

\subsection{Regional Accuracy Under Label Skew}
\label{sec:regional}
\begin{table}[t]
\centering
\caption{Geo-4R test accuracy (\%), mean $\pm$ SD over seeds 42--44.
Asynchronous rows give the staleness rule and $\eta_s$ and average servers
equally. All rows use 180 virtual seconds except the 540\,s HierFL extension.}
\label{tab:geo-accuracy}
\setlength{\tabcolsep}{3pt}
\begin{tabular}{lrr}
\hline
Configuration & Balanced & Concentrated\\
\hline
% Generated by scripts/generate_geo_results.py from paper 8a73213c93732fce02c26b547eb31f8d64334a6f.
\emph{IID} & & \\
HierFL, 180 s & $ 49.15\pm0.19 $ & $ 49.14\pm0.18 $ \\
HierFL, two edge rounds & $ 50.09\pm0.27 $ & $ 50.11\pm0.30 $ \\
Reciprocal, 0.6 & $ 48.74\pm0.18 $ & $ 40.97\pm0.19 $ \\
Wave-relative, 0.6 & $ 58.48\pm0.81 $ & $ 60.42\pm0.90 $ \\
HierFL, 540 s & $ 65.28\pm0.40 $ & $ 65.26\pm0.36 $ \\
\hline
\emph{Three classes per client} & & \\
HierFL, 180 s & $ 42.18\pm1.03 $ & $ 42.14\pm1.07 $ \\
Reciprocal, 0.6 & $ 42.14\pm1.41 $ & $ 35.37\pm1.49 $ \\
Wave-relative, 0.6 & $ 41.73\pm4.32 $ & $ 46.42\pm1.71 $ \\
Wave-relative, 0.1 & $ 46.45\pm2.21 $ & $ 46.80\pm1.69 $ \\
HierFL, 540 s & $ 52.63\pm2.74 $ & $ 52.17\pm2.93 $ \\
\hline

\end{tabular}
\end{table}

\begin{figure}[t]
\centering
\definecolor{geoBlue}{HTML}{205789}
\definecolor{geoOrange}{HTML}{B9480D}
\begin{tikzpicture}[x=0.235cm,y=0.60cm,font=\footnotesize]
\fill[blue!5] (-16.1,-5.5) rectangle (16.9,-3.5);
\foreach \x in {-5,0,5,10} {
  \draw[black!18] (\x,0.5) -- (\x,-5.5);
  \node[below] at (\x,-5.5) {$\x$};
}
\draw[black!65] (0,0.5) -- (0,-5.5);
\node[anchor=east] at (16.9,1.05) {Mean};
\node[anchor=east] at (-7.9,1.05) {Seed};
\foreach \x/\seed in {-6/42,0/43,6/44} {
  \node[right] at (\x,1.05) {\seed};
}
\fill[geoBlue] (-6,1.05) circle (1.7pt);
\fill[geoOrange] (0,1.05) ++(-1.6pt,-1.6pt) rectangle ++(3.2pt,3.2pt);
\draw[black,thick,fill=white] (6,1.05) circle (1.6pt);
\newcommand{\GeoRow}[4]{
  \node[anchor=east] at (-7.9,#1) {#2};
  \node[anchor=east] at (16.9,#1) {$#4$};
  \foreach \a/\b/\c in {#3} {
    \fill[geoBlue] (\a,#1+0.19) circle (1.7pt);
    \fill[geoOrange] (\b,#1) ++(-1.6pt,-1.6pt) rectangle ++(3.2pt,3.2pt);
    \draw[black,thick,fill=white] (\c,#1-0.19) circle (1.6pt);
  }
}
\input{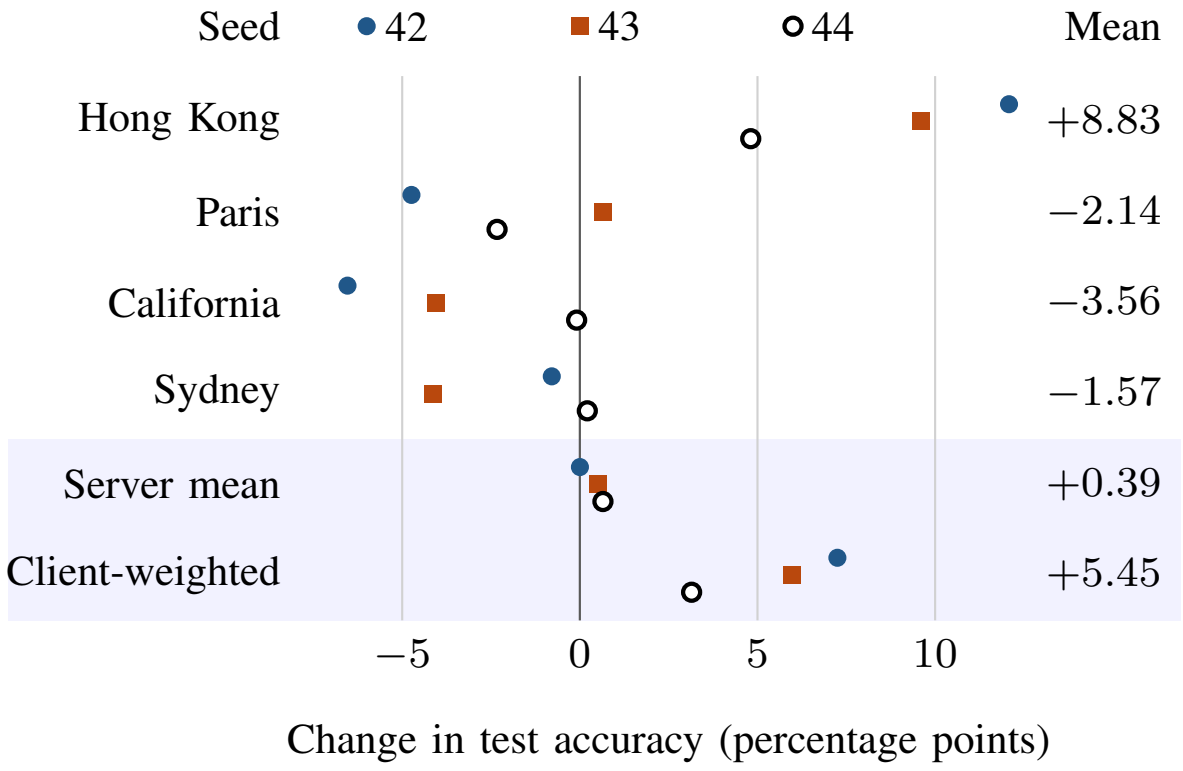}
\node at (2.5,-6.85) {Change in test accuracy (percentage points)};
\end{tikzpicture}
\caption{Effect of lowering $\eta_s$ from 0.6 to 0.1 with wave-relative
staleness at 180\,s. Each symbol pairs two runs at the same seed on
concentrated Geo-4R with three classes per client. The shaded rows summarize
the same four regional models under different weights.}
\label{fig:geo-regions}
\end{figure}

So far, we have mostly judged asynchronous training by its average
across servers. Under label skew, this average can hide what happens in
individual regions. We examine this effect by lowering $\eta_s$ from 0.6
to 0.1 under wave-relative weighting, with three classes per client and
70 clients in Hong Kong (\tabref{tab:geo-accuracy},
\figref{fig:geo-regions}). At $\eta_s=0.6$, Hong Kong scores 39.49\%, or
9.24 points below the mean of the other three servers. At $\eta_s=0.1$,
it reaches 48.31\%, a mean gain of $8.83\pm3.69$ points.

The other regions lose accuracy on average, by 2.14 points in Paris,
3.56 in California and 1.57 in Sydney. Individual seeds can deviate from
this pattern, with Paris gaining 0.66 points at seed 43 and Sydney 0.21
at seed 44. How large the overall gain appears therefore depends on the
average. It is only $0.39\pm0.34$ points with equal server weights but
$5.45\pm2.10$ points (42.26\% to 47.71\%) with weights proportional to
client count. For this placement, $A_{\mathrm{cli}}=0.6
A_{\mathrm{HK}}+0.4 A_{\mathrm{srv}}$. We compute all differences before
rounding.

With 25 clients per server, the two averages coincide. Lowering $\eta_s$
raises accuracy from 41.73\% to 46.45\%, from slightly below the HierFL
mean of 42.18\% to above it. At $\eta_s=0.6$, wave-relative weighting
also trails reciprocal weighting by 0.41 points on average, although the
sign varies across seeds ($+4.28$, $-2.38$ and $-3.14$ points for seeds
42--44).

\begin{table}[t]
\centering
\caption{Change in accuracy (percentage points) when lowering
$\eta_s$ from 0.6 to 0.1 with 70 clients in Hong Kong and three
classes per client. The last two columns average all four regions
with equal weight per server or per client.}
\label{tab:geo-checkpoints}
\setlength{\tabcolsep}{3.6pt}
\begin{tabular}{rrrrrrr}
\hline
& \multicolumn{4}{c}{Hong Kong by seed} & \multicolumn{2}{c}{All regions}\\
\cline{2-5}\cline{6-7}
Time (s) & 42 & 43 & 44 & Mean & Server & Client\\
\hline
% Generated by scripts/generate_geo_results.py from paper 8a73213c93732fce02c26b547eb31f8d64334a6f.
30 & $+2.17$ & $-1.42$ & $+5.97$ & $+2.24$ & $-0.90$ & $+0.99$ \\
60 & $+10.40$ & $-7.45$ & $+4.32$ & $+2.42$ & $-1.54$ & $+0.84$ \\
90 & $+3.13$ & $+5.67$ & $+7.62$ & $+5.47$ & $+0.21$ & $+3.37$ \\
120 & $+8.92$ & $+5.03$ & $+12.64$ & $+8.86$ & $+0.27$ & $+5.43$ \\
150 & $+8.01$ & $+4.73$ & $+16.90$ & $+9.88$ & $+1.92$ & $+6.69$ \\
180 & $+12.08$ & $+9.59$ & $+4.81$ & $+8.83$ & $+0.39$ & $+5.45$ \\
\hline

\end{tabular}
\end{table}

The gain in Hong Kong takes time to emerge
(\tabref{tab:geo-checkpoints}). At 60\,s, lowering $\eta_s$ raises
accuracy there by 10.40 points for seed 42 but lowers it by 7.45 for
seed 43. Across seeds, the server mean falls while the client-weighted
mean rises. From 90\,s onward, Hong Kong benefits at every evaluation
for all three seeds. The size of the gain still fluctuates and shrinks
from 16.90 to 4.81 points in the last 30\,s at seed 44. All six
evaluations use the same three pairs of runs, so they do not provide
independent confirmation.

The update counts do not explain these differences. Within each pair,
the configuration records differ only in the server learning rate and
output filename. Under concentrated placement, each server incorporates
the same number of client updates and peer models at both rates at every
evaluation. For seed 42, Hong Kong incorporates 5,652 client updates and
284 peer models by 180\,s, compared with 322 and 285 in Sydney.

Even with matching counts, however, the models need not have the same
age. In Sydney, the model age reaches 5,498 at $\eta_s=0.6$ and 4,756 at
0.1, whereas in Hong Kong it reaches 5,652 in both runs. The server
learning rate affects how far the local model age advances during a peer
exchange (Section~\ref{sec:engines}) and can therefore change the weight
of later client updates.

\begin{table}[t]
\centering
\caption{Regional test accuracy at 180\,s with three classes per
client and wave-relative weighting. Each row averages the lowest
and highest scores (\%) and their gap (points) over seeds 42--44.}
\label{tab:geo-extremes}
\setlength{\tabcolsep}{5pt}
\begin{tabular}{lrrrr}
\hline
Clients per region & $\eta_s$ & Lowest & Highest & Gap\\
\hline
% Generated by scripts/generate_geo_results.py from paper 8a73213c93732fce02c26b547eb31f8d64334a6f.
70/10/10/10 & 0.6 & 39.49 & 51.34 & 11.85 \\
70/10/10/10 & 0.1 & 43.73 & 49.94 & 6.21 \\
25/25/25/25 & 0.6 & 36.78 & 46.79 & 10.01 \\
25/25/25/25 & 0.1 & 45.00 & 47.93 & 2.92 \\
\hline

\end{tabular}
\end{table}

Lowering $\eta_s$ also narrows the gap between regions
(\tabref{tab:geo-extremes}). Under concentrated placement, Hong Kong has
the lowest accuracy at $\eta_s=0.6$ for all three seeds. At 0.1, the
minimum occurs in Paris, California and Hong Kong for seeds 42, 43 and
44, respectively. The minimum increases for every seed, from 39.49\% to
43.73\% on average. The mean range decreases from 11.85 to 6.21 points,
but part of this decrease reflects a lower maximum.

A higher minimum therefore does not mean that every region improves. At
seed 42, for example, accuracy in Paris falls from 48.72\% to 43.98\%,
which is still 5.98 points above the previous minimum of 38.00\% in Hong
Kong.

Under balanced placement, by contrast, both the mean minimum and the
mean maximum increase, and the mean range decreases from 10.01 to 2.92
points. The client update counts again match at every evaluation,
although servers incorporate one to three additional peer models at the
lower rate by 180\,s.

\subsection{Learning Rates and Policy Selection}
\label{sec:prospective-results}
So far, we have compared the two staleness rules at a common
$\eta_s=0.6$, which could favor one of them. We therefore vary $\eta_s$
on IID data with 70 clients in Hong Kong. Under reciprocal weighting,
increasing $\eta_s$ from 0.6 to 1.0 raises accuracy at 180\,s from
40.97\% to 44.36\%. Wave-relative weighting achieves 53.98\% at
$\eta_s=0.05$ and 60.42\% at 0.6. The ordering is consistent across
seeds.

Even at $\eta_s=0.05$, wave-relative weighting outperforms reciprocal
weighting at $\eta_s=1.0$, by $9.62\pm0.74$ points. This pair comes
closer to equal update weights but does not match them. Both runs
process the same number of updates at each seed, yet their mean update
weights differ by about 32\% at seed 42 (\blendpct{0.0211} vs.\
\blendpct{0.0160}). The mean is higher under wave-relative weighting in
Hong Kong (\blendpct{0.0253} vs.\ \blendpct{0.0151}) and lower in Paris
(\blendpct{0.0097} vs.\ \blendpct{0.0216}). Changing $\eta_s$ also
changes peer weights, so this comparison cannot isolate the effect of
normalizing staleness.

The weights also let us check the fixed-order example from
Section~\ref{sec:engines}. For reciprocal weighting at $\eta_s=1$, the
median weight in Hong Kong at seed 42 matches the predicted $1/70$. The
90th percentile reaches $1/64$, showing that individual updates can
exceed this value.

% Generated from verified prospective confirmation cases.
\begin{table}[t]
\centering
\caption{Validation-selected policy (\texttt{fixed}) versus the reference policy: test accuracy (\%) at 120 virtual seconds, seeds 47--51.}
\label{tab:prospective-results}
\setlength{\tabcolsep}{3pt}
\begin{tabular}{lrrr}
\hline
Placement & Reference & Selected & HierFL \\
\hline
50/50/50/50 & 13.19 $\pm$ 2.70 & 39.63 $\pm$ 1.30 & 40.31 $\pm$ 1.11 \\
140/20/20/20 & 12.48 $\pm$ 2.09 & 25.25 $\pm$ 1.16 & 40.32 $\pm$ 1.13 \\
\hline
\end{tabular}
\end{table}

\paragraph{Policy selection}
The policy study asks how far changes to the asynchronous protocol can
close the gap to HierFL while keeping reciprocal weighting. Among the
nine policies, \texttt{fixed} achieved the highest validation accuracy
(22.76\%), followed by the variant with variable training times
(22.13\%) and the policy without feedback (19.54\%). On the test set, it
nearly matched HierFL with 50 clients per server, trailing by
$0.68\pm0.29$ points. With 140 clients on one server, the gap widened to
$15.07\pm1.16$ points (\tabref{tab:prospective-results}).

Compared with the reference policy, which reached only 13.19\% and
12.48\%, \texttt{fixed} gained $26.45\pm2.89$ and $12.77\pm2.70$ points
across five seeds. As controls, we also ran both protocols without
splitting clients across servers. The synchronous control with one
client group reached $40.31\pm1.12$\%, consistent
with~\eqref{eq:regrouping}, and the asynchronous control with one server
reached $33.99\pm1.58$\%.

% Generated from verified archives; do not edit numeric cells.
\begin{table}[t]
\centering
\caption{Learning-rate feedback sensitivity: asynchronous test accuracy (\%) and loss at 60 virtual seconds, mean and sample SD over seeds 42--44. Only $\beta$ differs within each placement.}
\label{tab:lr-ablation}
\setlength{\tabcolsep}{3.5pt}
\begin{tabular}{llrr}
\hline
Placement & Feedback & Accuracy (\%) & Loss \\
\hline
50/50/50/50 & $\beta=0.05$ & 11.77 $\pm$ 2.44 & 2.300 $\pm$ 0.000 \\
50/50/50/50 & $\beta=0$ & 24.06 $\pm$ 1.53 & 2.171 $\pm$ 0.059 \\
140/20/20/20 & $\beta=0.05$ & 12.14 $\pm$ 2.44 & 2.301 $\pm$ 0.000 \\
140/20/20/20 & $\beta=0$ & 14.62 $\pm$ 2.64 & 2.291 $\pm$ 0.003 \\
\hline
\end{tabular}
\end{table}

\paragraph{Client learning-rate feedback}
Why does the reference policy perform so poorly? The 60\,s experiment
isolates its learning-rate feedback. With feedback, the policy stays
close to chance (10\% accuracy, \tabref{tab:lr-ablation}). It combines
Spyker's penalty $\beta=0.05$ with our lower base learning rate
$\eta_0=0.01$, which gives $\rho=5$ and clips most client learning rates
to the minimum.

The delay model lets us predict how often this happens. All clients
train at the base rate in the first wave. Since each active client has
submitted exactly one update when its first feedback is computed, the
second wave also uses the base rate. Clipping can therefore affect the
last 71 of 73 waves. Equation~\eqref{eq:wave-floor} predicts
$71\times160=11{,}360$ such updates out of 14,600
(\ReconstructedCompletedFloorPct\%), and the traces match this count in
every reference run of the asynchronous protocol.

The burden is not shared evenly across clients. On the 140-client
server, 96--99 clients train at the minimum rate in all 71 eligible
waves, whereas 14--15 never reach it. In balanced placement, the count
per client ranges from 34 to 70.

Removing the penalty at the same update count raises accuracy by
$\LearningRateAblationDelta\pm\LearningRateAblationSD$ points in
balanced placement. In concentrated placement, the change is less
consistent, at
$\LearningRateAblationConcentratedDelta\pm\LearningRateAblationConcentratedSD$
points and ranging from $-0.60$ to $+7.45$. The gain is smaller than in
balanced placement at all three seeds. Four repeats with the same seeds
change arrival order and shift scores by $-0.28$ to $+0.90$ points while
preserving this pattern.

\begin{figure}[t]
\centering
\definecolor{curveBlue}{HTML}{205789}
\definecolor{clipOrange}{HTML}{AC420F}
\begin{tikzpicture}[x=1.32cm,y=0.118cm,font=\footnotesize]
\foreach \level in {30,40,50,60}{
  \draw[black!20] (-0.45,\level) -- (4.45,\level);
  \node[anchor=east] at (-0.48,\level) {\level};
}
\node[rotate=90] at (-1.10,45) {Test accuracy (\%)};
\fill[blue!5] (-1.4,11) rectangle (4.45,17);
\node[anchor=east] at (-0.48,24) {$\rho$};
\node[anchor=east] at (-0.48,14) {Clipped};
\newcommand{\FeedbackPoint}[5]{
  \draw[curveBlue,thick] (#1,{#3-#4}) -- (#1,{#3+#4});
  \foreach \sign in {-1,1}{
    \draw[curveBlue,thick] ({#1-0.065},{#3+\sign*#4}) -- ({#1+0.065},{#3+\sign*#4});
  }
  \fill[curveBlue] (#1,#3) circle (1.7pt);
  \node[text=curveBlue,anchor=south,fill=white,inner sep=1.5pt] at (#1,{#3+#4+0.8}) {#3};
  \node at (#1,24) {#2};
  \node[text=clipOrange] at (#1,14) {#5\%};
}
\input{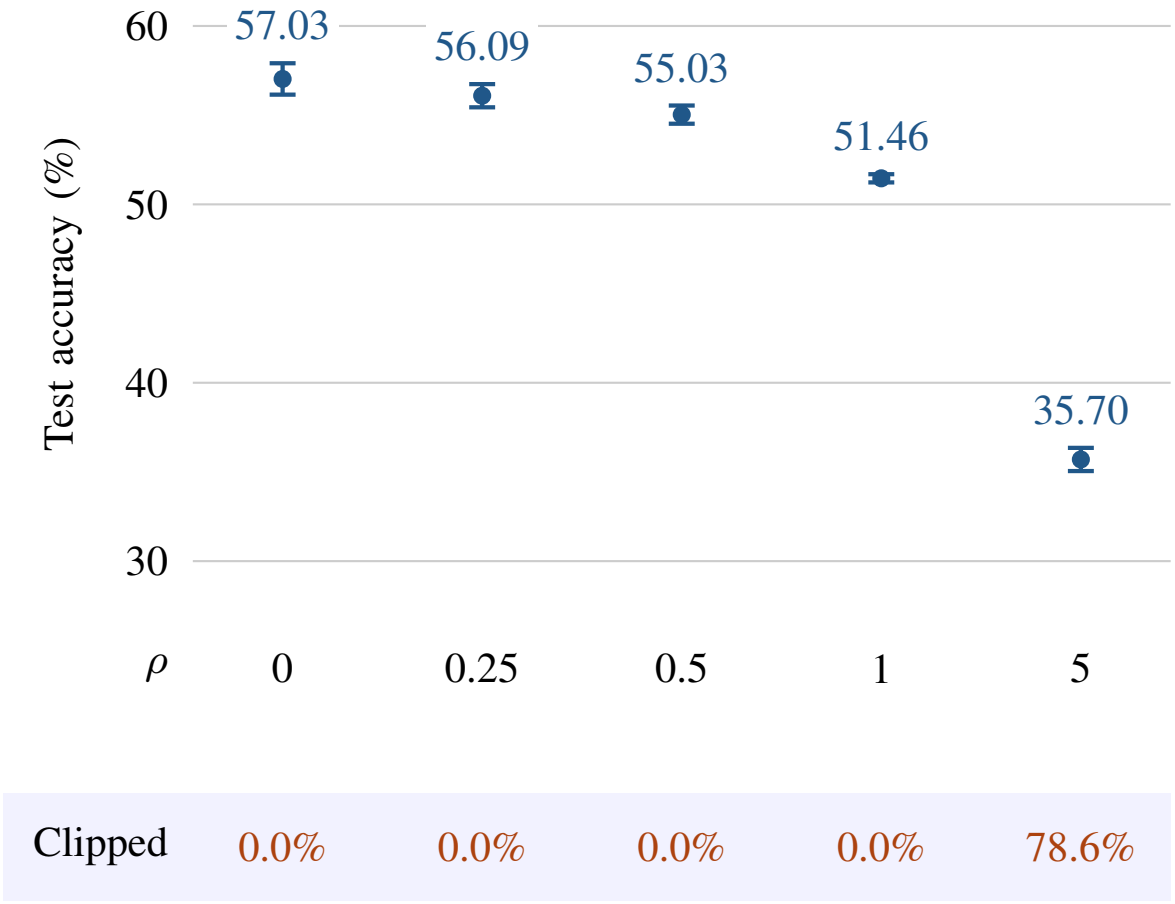}
\end{tikzpicture}
\caption{Unscaled feedback in concentrated Geo-4R with IID data.
For each $\rho=\beta/\eta_0$, points and bars show mean accuracy
at 120\,s and one SD across seeds 42--44. The shaded row shows
how often clients received the minimum rate at seed 42.}
\label{fig:geo-feedback}
\end{figure}

Geo-4R shows that feedback can reduce accuracy even without clipping
(\figref{fig:geo-feedback}). All five settings yield 5,028 updates, but
mean accuracy falls from 57.03\% without feedback to 51.46\% at
$\rho=1$. The seed-42 trace shows no clipping at either setting, while
the mean rate assigned for the next fit falls from 0.0100 to 0.0053. At
$\rho=5$, 3,952 of 5,028 assignments reach the minimum and mean accuracy
falls to 35.70\%. We did not sample intermediate ratios between one and
five.

\subsection{Network and Runtime Evaluation} We next vary the network
itself, using the six-client experiment. With two clients per server and
uniform links, HierFL reaches \PrimaryHomHierBal\% after 300\,s and
asynchronous training reaches \PrimaryHomSpyBal\%. Slowing the regional
links reduces these scores to \PrimaryHetHierBal\% and
\PrimaryHetSpyBal\%, respectively. HierFL loses more accuracy. Each of
its rounds waits for the slowest region, and it completes nine rounds
instead of 20.

Placement has the opposite effect. Assigning four of the six clients to
one server changes HierFL accuracy by at most 0.06 points. Asynchronous
accuracy with reciprocal weighting falls at every seed, by an average of
\SpykerHomPlacementDrop\ points on uniform links and
\SpykerHetPlacementDrop\ on heterogeneous links. This drop occurs even
though the servers communicate more often. By the time they have
received 126 updates, they have exchanged models 40 times under
concentrated placement and ten times under balanced placement.

\begin{table}[t]
\centering
\caption{Wall time for 60 clients on one Colab host, seed 42.
Speedup is the ratio of CPU to GPU time before rounding.}
\label{tab:runtime}
\setlength{\tabcolsep}{4pt}
\begin{tabular}{lrrrr}
\hline
Engine & Updates & CPU (s) & T4 (s) & Speedup\\
\hline
% Generated by generate_runtime_table.py from colab-t4.json.
HierFL & 720 & 917.0 & 121.7 & $7.53\times$ \\
Asynchronous & 958 & 1153.2 & 141.1 & $8.17\times$ \\
\hline

\end{tabular}
\end{table}
Turning to wall-clock time, the separate Colab benchmark shows that the
batched GPU worker runs both simulations faster (\tabref{tab:runtime}).
Each CPU/GPU pair matched in update count and event sequence hash, which
excludes model weights. Final accuracy differed by 0.06 points for
HierFL and 0.03 for asynchronous training. In CPU runs, process-level
samples showed zero GPU memory use by the training workers and periodic
evaluator. Running the GPU tests first may have affected the timings.

\subsection{Validation and Scalability}
Finally, we check whether the simulator follows its own delay model and
how many clients it can handle. For a \ModelPayloadBytes-byte payload,
\eqref{eq:train-total} and~\eqref{eq:total-delay} predict about
\simseconds{\ClientCycleSeconds} per asynchronous client cycle and
\simseconds{\HierRoundSeconds} per HierFL round. Over 60\,s, each client
should therefore deliver \SpykerExpectedUpdates\ updates in asynchronous
training and \HierExpectedUpdates\ in HierFL. Every client matched these
predictions in all 12 reference runs. HierFL reaches
\PopulationBalancedHier\% in both placements, a paired difference of
$\PopulationHierPlacementDelta\pm\PopulationHierPlacementSD$ points,
consistent with~\eqref{eq:regrouping}.

To verify the reported accuracies, we independently scored 222
checkpoints from the controlled studies on the checksum-verified test
set. Using the original image layout reproduced every recorded accuracy
exactly.

Memory limits how many clients fit on one host. In tests spanning two
virtual seconds in a 22\,GiB container, the servers received updates
from all 2,000 hierarchical clients (16.6\,GiB peak) and 1,000
asynchronous clients (13.2\,GiB peak). The asynchronous test completed
with a 6\,GiB Ray object store for messages. With a 4\,GiB object store,
the memory guard stopped runs with both four and eight workers at
19.6--20.1\,GiB peak usage.

\section{Discussion}
\label{sec:discussion}
\subsection{What Regional Checkpoints Reveal}
A single average answers only one of two questions. Weighting all
servers equally (25\% each) shows how well a typical regional model
performs. Weighting by client share (70\% for Hong Kong and 10\% for
Sydney) shows how accurate a model the typical client receives. Because
FedSim scores each region separately, we can report both and see where
they diverge. Both averages use a common test set, however. To see
whether accuracy also falls on the class distributions of clients in
Paris, we would need representative local test data.

\subsection{Interaction between Staleness and Label Skew}
The results under label skew suggest that large update weights can
become a disadvantage. When each client trains on three classes,
consecutive updates can favor different subsets of labels. At seed 42,
decreasing $\eta_s$ from 0.6 to 0.1 reduces the mean weight of an
incoming client model in Hong Kong from 30.4\% to 5.1\%, which limits
the influence of any single client's data on the aggregate. Since
$\eta_s$ also affects peer exchanges, the observed improvement cannot be
attributed solely to the reduction in client weights.

The comparison of the staleness rules at $\eta_s=0.6$ is consistent with
this view (\tabref{tab:geo-accuracy}). With 25 clients per server, the
advantage of wave-relative weighting on IID data ($9.74\pm0.70$ points)
largely disappears under label skew ($-0.41\pm4.08$). With 70 clients in
Hong Kong, it decreases from $19.45\pm0.71$ to $11.04\pm0.96$ points.
Since partition sizes also vary, we cannot attribute these changes to
class composition alone.

\subsection{Comparison of Training Budgets}
Neither equal time nor equal work alone gives a complete comparison. At
300\,s, FedSim's logs show 367 asynchronous updates and 212 HierFL
updates for each of the 200 clients, so the deadline favors the protocol
that processes updates faster. At 367 updates per client, both protocols
have processed each image equally often. In Geo-4R, however, even equal
totals can hide unequal regional contributions. In the concentrated IID
setting at seed 42, Sydney accounts for 10\% of clients but only 320 of
7,571 asynchronous updates (4.2\%), whereas each HierFL round includes
all clients.

\subsection{Limitations}
The main limitation concerns the network model. FedSim limits each
transfer independently, so concurrent transfers never slow each other
down. In the concentrated IID setting, Hong Kong receives about 5,640
asynchronous uploads of \ModelPayloadBytes\ bytes in 180\,s, equivalent
to 622\,Mbps. A shared 100\,Mbps interface could receive at most 906
such uploads before accounting for peer traffic. HierFL is affected as
well. In balanced placement, Sydney's 25 clients upload 496.3\,Mbit per
round. Sharing 25\,Mbps would require at least 19.85\,s for uploads
alone, versus 7.5\,s per simulated round (24 in 180\,s). It therefore
remains unclear which protocol would lead on shared links. We have yet
to measure contention or calibrate link delays.

The training setup also limits how far the results generalize. We use
fixed deadlines and a single CNN on CIFAR-10, which limits conclusions
about convergence. The five additional HierFL runs cover only
concentrated placement, and Geo-4R covers three seeds and one form of
label skew. For the selected policy, we cannot isolate the effects of
the individual changes.

Finally, some records are incomplete or not fully independent. Only 17
Geo-4R runs have trace summaries, and we resumed one feedback experiment
after an unexplained Ray failure. In Geo-4R and the staleness study,
each client's shuffle seed is the run seed plus its index, so adjacent
runs reuse seeds across clients. All SDs are thus descriptive.

\subsection{Future Work}
Our results leave three questions open. The first is why wave-relative
weighting performs better. It normalizes staleness but also gives client
updates much larger weights, and our experiments cannot separate the two
effects. Tuning $\eta_s$ in~\eqref{eq:client-blend}
and~\eqref{eq:relative-staleness} separately for each server would let
us compare both rules at the same mean update weight, provided that the
peer rate in~\eqref{eq:peer-blend} stays fixed. A further baseline could
give every update on a server the same constant weight. If it performed
equally well, adapting to staleness would offer little benefit in this
setting.

The second question is whether asynchronous training keeps its lead at a
fixed deadline when clients share bandwidth. Modeling shared queues and
calibrating them against measured traffic would show how much of this
lead depends on giving each transfer the full link rate.

The third question is what regional accuracy means for the clients
themselves. Under label skew, clients may see a different accuracy on
their own data than on our common test set. Local test sets would show
whether the gain in Hong Kong reaches its clients and whether clients in
the other regions lose accuracy.

\newpage
\section{Conclusion}
\label{sec:conclusion}
FedSim combines an editable network graph with a shared discrete-event
scheduler for hierarchical and asynchronous FL. In all 12 reference
runs, per-client update counts matched the delay model, and we
independently reproduced the recorded accuracies of all 222 checkpoints
we examined.

We used FedSim to compare two staleness rules. With 140 of 200 clients
on one server, wave-relative weighting raised mean accuracy by
\StaleConDeltaAbs\ points over reciprocal weighting. It also gave client
updates much larger weights, so we cannot isolate the effect of
normalization.

Whether asynchronous training outperforms HierFL depended on the basis
of comparison. Under our per-transfer bandwidth model, asynchronous
training with wave-relative weighting led by \RefRelTimeDeltaAbs\ points
at 300\,s. Once both protocols had processed 73,400 updates, HierFL led
by \RefRelWorkDeltaAbs\ points. The ranking reversed for all five seeds.

The choice of average mattered as well. In the exploratory study under
label skew, a lower server learning rate raised mean accuracy by 8.83
points in Hong Kong, but losses elsewhere left a gain of only 0.39
points across servers. By linking each regional model to its update
history, FedSim lets researchers identify which regions gained and test
whether a protocol's lead at a fixed deadline persists at equal work.

\section*{Artifact Availability}
Zenodo~\cite{fedsimartifacts} hosts the controlled studies. The source
package includes results for all 69 Geo-4R runs, four Colab timings and
analysis scripts documented in \texttt{anc/README.txt}. The Geo-4R
records omit the network graphs. Six IID HierFL runs also lack full
settings and checksums.
FedSim~\cite{fedsimproject} provides the
\href{https://github.com/FedSim-Research/fedsim/tree/570812b72c343bcd56b0e2dc7629db0a3df91fb9}{simulator}
and the
\href{https://github.com/FedSim-Research/fedsim/blob/8fc708cdb1b5498818ec5567cae80adc8deff769/notebooks/colab_gpu_benchmark.ipynb}{benchmark notebook}.
The text and original figures are licensed under
\href{https://creativecommons.org/licenses/by/4.0/}{CC BY 4.0}.

\section*{Use of Generative AI}
We used generative AI to help draft and revise the manuscript
and to review and test the simulator code. The authors take full
responsibility for the content of this paper.

\clearpage
\IEEEtriggeratref{20}
\renewcommand{\IEEEbibitemsep}{3pt}

\end{document}